\documentclass[10pt,a4paper]{article}

\usepackage[margin=0.95in]{geometry}
\usepackage[T1]{fontenc}
\usepackage[utf8]{inputenc}
\usepackage{lmodern}
\usepackage{microtype}
\usepackage{amsmath,amssymb,amsthm}
\usepackage{booktabs}
\usepackage{multirow}
\usepackage{tabularx}
\usepackage{graphicx}
\usepackage{xcolor}
\usepackage{algorithm}
\usepackage{algpseudocode}
\usepackage{enumitem}
\usepackage{caption}
\usepackage[hidelinks,colorlinks=true,linkcolor=blue!55!black,citecolor=teal!60!black,urlcolor=blue!60!black]{hyperref}

\newcommand{\TTFT}{\mathrm{TTFT}}
\newcommand{\TPOT}{\mathrm{TPOT}}

\newcommand{\DRAM}{\mathrm{DRAM}}
\newcommand{\SSD}{\mathrm{SSD}}
\newcommand{\predTTFT}{\widehat{\mathrm{TTFT}}}
\newcommand{\Tlim}{T_{\mathrm{lim}}}
\newcommand{\Tslo}{T_{\mathrm{SLO}}}
\newcommand{\yes}{\bullet}
\newcommand{\partly}{\circ}
\newcommand{\no}{\text{--}}

\title{\textbf{Closed-Loop Routing and Reuse-Value KV Cache\\ Management for Disaggregated Agentic LLM Serving}}

\author{Chaofan Ling\\
Shenzhen Research Institute of Big Data\\
\texttt{lingchaofan@sribd.cn}}
\date{}

\begin{document}
\maketitle

\begin{abstract}
Multi-turn agentic workloads send long, prefix-reusable prompts separated by heavy-tailed tool execution delays. In prefill--decode (PD) disaggregated serving clusters with distributed DRAM and SSD key--value (KV) cache pools, request routing and cache retention form a coupled control loop: routing determines where KV state is produced and fetched, while retention determines which prefixes remain fast to access on later turns. Existing systems optimize routing and eviction separately, resulting in hotspot queueing under session affinity, excessive cross-node transfers under load-balanced dispatch, or premature demotion of active sessions under recency-based eviction. We formulate joint prefill routing and tiered KV retention as maximizing sustainable throughput under a tail time-to-first-token (TTFT) service-level objective (SLO). Both decisions share a structural TTFT cost model that accounts for queueing backlog, wait--load overlap, multi-channel link contention, recomputation fallback, and online quantile calibration. Using this cost model, we pair single-authority soft-holder residency and hazard-conditioned expected-savings-per-token retention with two routing policies: deadline-bounded minimum-work routing (\textsc{DB-MinWork}) and Erlang-C congestion-priced routing (\textsc{CP-Route}). In discrete-event simulations of 3- and 8-instance prefill pools on synthetic workloads and real Claude Code sessions from AgentX, our closed-loop policies raise sustainable throughput by $1.33\times$--$1.82\times$ over least-loaded shared-pool dispatch, $1.49\times$--$2.50\times$ over sticky local caching, and $1.12\times$--$1.26\times$ over greedy minimum-TTFT routing. Ablations show that aggregate token hit rate ($92$--$94\%$) poorly predicts capacity in tiered pools, reuse-value retention drives the bulk of the throughput gain while \textsc{DB-MinWork} cuts cross-node KV reads by $41$--$54\%$ relative to \textsc{CP-Route} ($44$--$60\%$ relative to minimum-TTFT), and online quality monitoring with LRU fallback protects against degraded revisit metadata.
\end{abstract}

\noindent\textbf{Keywords:} LLM serving, prefill--decode disaggregation, KV cache management, cache-aware routing, tiered storage, agentic workloads

\section{Introduction}
\label{sec:intro}

Agents built on large language models (LLMs), such as coding, retrieval, and tool-use assistants, now account for a substantial share of production inference traffic~\cite{nixon2026yearserving,semianalysis2026agentx,tiwari2026cachewise}. Unlike single-turn queries, an agent runs in an iterative loop: the model emits an action or tool call, waits while an external tool (such as code search, test execution, or compilation) runs, and submits the full interaction history together with the new tool output on the next turn. As a result, agentic requests have large inputs and short outputs. In the SemiAnalysis AgentX corpus of Claude Code traces, the median request carries $142\text{K}$ input tokens but produces only $444$ output tokens~\cite{semianalysis2026agentx}. Because consecutive turns share almost their entire prefix, reusing cached key--value (KV) states across turns is the primary lever for bounding time-to-first-token (TTFT) and sustaining cluster throughput~\cite{kwon2023pagedattention,zheng2024sglang,qin2025mooncake}.

Modern large-scale inference clusters separate compute-bound prefill from memory-bandwidth-bound decoding through prefill--decode (PD) disaggregation~\cite{zhong2024distserve,patel2024splitwise,zuo2025cloudmatrix384}. Because long-context agentic working sets rapidly exceed accelerator high-bandwidth memory (HBM), disaggregated prefill pools aggregate host DRAM and local NVMe SSDs across nodes into a distributed, tiered KV cache pool accessible over cluster interconnects~\cite{qin2025mooncake,gao2024cachedattention,liu2025lmcache,xie2026strata}. Maximizing sustainable throughput under a tail TTFT service-level objective (SLO) in this architecture requires solving two coupled problems:

\begin{enumerate}[leftmargin=1.5em,itemsep=2pt]
    \item \textbf{Cache locality versus load balance in prefill routing.} Pinning each user or session to a fixed prefill instance maximizes local DRAM hits, but skewed arrival traffic creates persistent hotspots and long queues. Conversely, load-balanced dispatch eliminates compute hotspots at the cost of frequent cross-node KV transfers or full recomputation. Even greedy cache-aware routers that minimize each request's predicted TTFT~\cite{qin2025mooncake} ignore the queueing externality imposed on later requests when cross-node fetches consume extra link and prefill service time.
    \item \textbf{Tiered KV retention under heavy-tailed inter-turn gaps.} Agentic tool execution times span orders of magnitude, from sub-second file lookups to multi-minute test and build runs~\cite{nixon2026yearserving,zou2026vesta}. Recency-based policies such as LRU rank idle entries solely by elapsed inactivity. Under memory pressure, LRU often demotes or evicts slow-tool sessions shortly before they resume while keeping fast-tool sessions that have already terminated. Because reading KV state from SSD or recomputing it is several times slower than reading from local DRAM, these misplaced evictions inflate prefill service times and reduce cluster capacity.
\end{enumerate}

These two problems interact in a closed loop. Routing determines where new KV deltas are produced, which links carry transfer traffic, and which cached prefixes are refreshed. Conversely, tiered retention determines whether a session's prefix stays in DRAM, drops to SSD, or is evicted altogether, shaping the candidate costs available to the router on the next turn. Prior systems optimize one side of this loop at a time. Distributed routers such as Mooncake~\cite{qin2025mooncake}, DualMap~\cite{yuan2026dualmap}, LMetric~\cite{zhang2026lmetric}, and Vesta~\cite{zou2026vesta} leave cache eviction to local recency heuristics, whereas reuse-aware eviction and tiering designs such as CacheWise~\cite{tiwari2026cachewise}, Continuum~\cite{li2025continuum}, TripleKV~\cite{jaiswal2026triplekv}, and CoRE/APP~\cite{ling2026core} optimize single-instance or pooled retention without coupling eviction value to multi-instance routing and interconnect costs.

We formulate joint prefill routing and tiered KV retention as an online throughput maximization problem subject to a tail-TTFT SLO, and connect both control loops through a shared structural TTFT cost model. The cost model captures chunked prefill compute, instance queue backlog, multi-channel KV transfer across DRAM, SSD, and peer links overlapped with queueing wait, dynamic fallback to full recomputation, and online quantile calibration. Built on this cost representation, our system pairs single-authority soft-holder residency and expected-savings-per-token retention across DRAM and SSD with two routing policies: \emph{deadline-bounded minimum-work routing} (\textsc{DB-MinWork}), which uses a single latency threshold $\Tlim$ to minimize per-request service work within an SLO headroom envelope, and \emph{congestion-priced routing} (\textsc{CP-Route}), which penalizes excess service work using an Erlang-C congestion factor.

We evaluate the design in a discrete-event prefill-pool simulator parameterized for multi-head latent attention (MLA) models with DeepSeek-V3-scale KV footprints~\cite{deepseek2024v3} on 3-instance and 8-instance pools, driven by both synthetic multi-turn agentic sessions and real Claude Code trajectories from AgentX~\cite{semianalysis2026agentx}. This paper makes the following contributions:

\begin{itemize}[leftmargin=1.5em,itemsep=2pt]
    \item \textbf{Problem formulation and shared structural cost model (Sections~\ref{sec:formulation}--\ref{sec:design}).} We decompose joint prefill routing and tiered KV retention into two online subproblems linked by a structural TTFT model that incorporates wait--load overlap, per-channel transfer serialization, recomputation crossover, and online quantile calibration.
    \item \textbf{Closed-loop routing and reuse-value retention (Section~\ref{sec:design}).} We combine single-authority soft-holder ownership and hazard-conditioned expected-savings-per-token DRAM/SSD retention with \textsc{DB-MinWork} and \textsc{CP-Route}, complemented by online quality monitoring and automatic LRU fallback.
    \item \textbf{Trace-driven evaluation and ablations (Section~\ref{sec:eval}).} Across 3P and 8P configurations on synthetic and AgentX workloads, our closed-loop policies increase sustainable SLO-compliant throughput by $1.33\times$--$1.82\times$ over least-loaded shared-pool routing, $1.49\times$--$2.50\times$ over sticky local caching, and $1.12\times$--$1.26\times$ over greedy minimum-TTFT shared-pool routing.
    \item \textbf{Systems analysis of tiered agentic serving (Sections~\ref{sec:eval}--\ref{sec:discussion}).} We show why aggregate token hit rate fails to distinguish policies with $38$--$82\%$ capacity differences, isolate the contribution of DRAM/SSD value retention ($+14$--$17\%$ over minimum-TTFT) and its interaction with congestion-priced routing ($+16$--$26\%$), characterize the throughput--traffic trade-off between \textsc{DB-MinWork} and \textsc{CP-Route}, report negative results for eight candidate extensions, and quantify robustness under stale telemetry and noisy revisit labels.
\end{itemize}

\section{Background and Motivation}
\label{sec:background}

\subsection{Disaggregated Prefill Pools and Tiered KV Storage}

In PD-disaggregated LLM serving~\cite{zhong2024distserve,patel2024splitwise,qin2025mooncake}, a cluster separates dedicated Prefill ($P$) instances from Decode ($D$) instances behind a request router (proxy). Each prefill instance uses chunked continuous batching~\cite{agrawal2024sarathi} to process prompt tokens up to a per-iteration token budget and transfers the resulting KV blocks to a decode worker for token generation. Because multi-turn agentic sessions accumulate large KV states that outgrow HBM, each prefill host exports a host DRAM cache tier and, optionally, an NVMe SSD tier to a distributed KV pool~\cite{qin2025mooncake,liu2025lmcache,xie2026strata}. A global directory tracks block locations across instances and tiers so that any prefill instance can fetch a reusable prefix either from local DRAM/SSD or remotely from a peer host over RDMA or high-speed Ethernet.

\subsection{Characteristics of Multi-Turn Agentic Workloads}

To ground our design in production traffic, we analyze the SemiAnalysis AgentX dataset (\texttt{cc-traces-\allowbreak weka-\allowbreak 062126}) of Claude Code sessions~\cite{semianalysis2026agentx}. Partitioning trajectories into prefix-contiguous request chains and splitting idle pauses longer than $30\text{ min}$ produces $10{,}421$ sessions and $98{,}827$ requests. Across the full dataset, the median prompt length is $142{,}016$ tokens (P95: $682{,}880$), whereas median newly appended tokens per turn are $700$ and median output length is $444$ tokens, yielding an ideal infinite-cache token hit rate of $97.0\%$. Inter-turn idle gaps are heavy-tailed, with P50, P90, and P99 of $3.6\text{ s}$, $52.4\text{ s}$, and $618.7\text{ s}$. Within the subset of sessions whose maximum context does not exceed $200\text{K}$ tokens ($9{,}491$ sessions, $46{,}217$ requests), ideal prefix reuse remains $92.0\%$, median prompt length is $62{,}528$ tokens (P95: $155{,}648$), and P50/P90/P99 inter-turn gaps are $1.7\text{ s}$, $21.2\text{ s}$, and $303.0\text{ s}$.

Two properties of these traces directly affect scheduling and cache management. First, \emph{inter-turn gaps vary widely across tool types}: file reads and searches return within a few seconds, whereas test suites and builds pause a session for tens to hundreds of seconds, consistent with other production measurements~\cite{nixon2026yearserving,zou2026vesta,tiwari2026cachewise}. Second, \emph{prompts are not strictly append-only}: context compaction, output truncation, and branch edits periodically overwrite earlier tokens, shrinking the longest common prefix (LCP) between consecutive turns and invalidating cached suffixes~\cite{ling2026core}.

\subsection{Quantitative Anatomy of the Coupled Control Problem}

Consider a turn with context length $n = 100\text{K}$ tokens and $h = 95\text{K}$ reusable prefix tokens on a DeepSeek-V3-class MLA model ($70.3\text{ KB/token}$ of KV state~\cite{deepseek2024v3}, or $6.68\text{ GB}$ for the reusable prefix). Under representative cluster parameters ($30\text{K}$ uncached tokens/s base prefill rate with $+20\%$ linear per-token attention cost per $100\text{K}$ context, $8{,}192$-token step budget with $0.03\text{ s}$ step overhead, $40\text{ GB/s}$ local DRAM bandwidth, $15\text{ GB/s}$ remote link bandwidth, and $6\text{ GB/s}$ SSD bandwidth):
\begin{itemize}[leftmargin=1.5em,itemsep=1pt]
    \item \textbf{Local DRAM hit:} Loading KV takes $0.17\text{ s}$ and prefilling the $5\text{K}$ new tokens takes $0.23\text{ s}$ ($0.40\text{ s}$ total service work).
    \item \textbf{Remote DRAM hit:} Cross-node transfer takes $0.45\text{ s}$ plus $0.23\text{ s}$ compute ($0.68\text{ s}$ service work).
    \item \textbf{Local SSD hit:} SSD read ($1.11\text{ s}$) plus host-to-device staging ($0.17\text{ s}$) takes $1.28\text{ s}$, giving $1.51\text{ s}$ of service work.
    \item \textbf{Full recomputation:} Prefilling all $100\text{K}$ tokens takes $4.39\text{ s}$, exceeding a $3.0\text{ s}$ TTFT SLO on its own.
\end{itemize}

This cost hierarchy exposes both control trade-offs. For routing, suppose instance $P_1$ holds the session's KV in DRAM with a $0.80\text{ s}$ compute queue, $P_2$ has a $0.20\text{ s}$ queue, and $P_3$ is idle. Because KV transfer overlaps with compute queueing, routing to $P_1$ yields $\TTFT = \max(0.80, 0.17) + 0.23 = 1.03\text{ s}$ with $0.40\text{ s}$ of service work, whereas routing to $P_2$ yields $\TTFT = \max(0.20, 0.45) + 0.23 = 0.68\text{ s}$ with $0.68\text{ s}$ of service work. A greedy minimum-TTFT router picks $P_2$ to save $0.35\text{ s}$ on a request that already meets the $3.0\text{ s}$ SLO easily, spending $0.28\text{ s}$ of extra network transfer work that contends with subsequent arrivals. If $P_1$'s queue grows to $2.00\text{ s}$, however, offloading to $P_2$ avoids risking an SLO violation.

\begin{figure}[t]
    \centering
    \includegraphics[width=\linewidth]{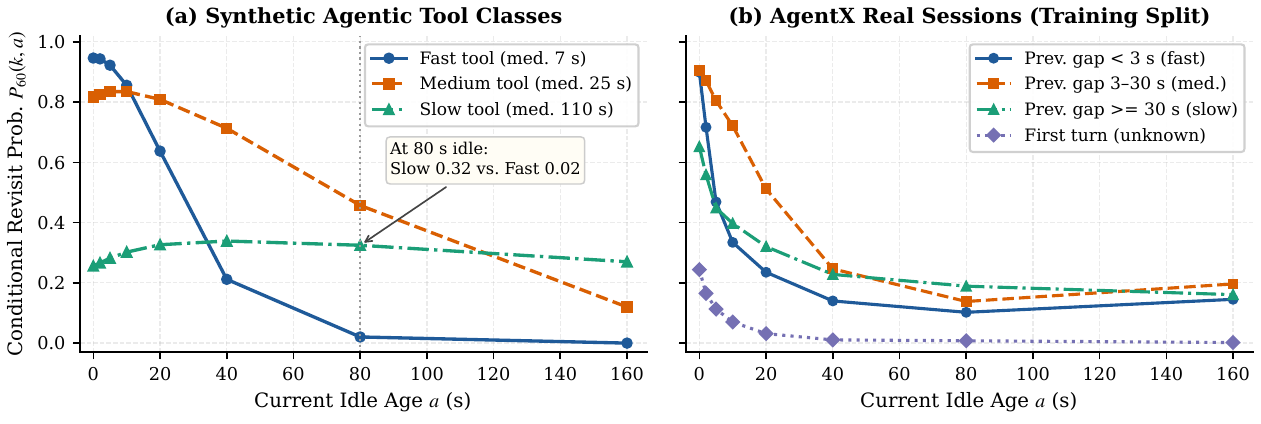}
    \caption{Conditional probability $P_{60}(k, a)$ that an idle session returns within the next $60\text{ s}$ given tool or gap class $k$ and elapsed idle age $a$. (a)~Synthetic workload with fast, medium, and slow log-normal tool classes. (b)~AgentX coding-agent sessions (training split) grouped by the preceding inter-turn interval.}
    \label{fig:revisit_curves}
\end{figure}

For retention, Figure~\ref{fig:revisit_curves} plots the empirical conditional probability $P_{60}(k, a)$ that an idle session of class $k$ returns within the next $60\text{ s}$ after waiting $a$ seconds, measured on our synthetic tool classes and the AgentX training split. At idle age $a = 80\text{ s}$, a fast-tool session (median $7\text{ s}$) has only a $2\%$ probability of returning within $60\text{ s}$ because most such sessions have already ended, whereas a slow-tool session (median $110\text{ s}$) still has a $32\%$ probability of returning. Because LRU orders victims strictly by elapsed idle time, it demotes or evicts an active slow-tool session at $83\text{ s}$ before a terminated fast-tool session at $73\text{ s}$.

\subsection{Gaps in Existing Serving Systems}

Table~\ref{tab:related_gap} compares recent LLM serving designs across six capabilities required for disaggregated long-context agentic inference. Routing systems including Mooncake~\cite{qin2025mooncake}, DualMap~\cite{yuan2026dualmap}, LMetric~\cite{zhang2026lmetric}, and Vesta~\cite{zou2026vesta} balance cache locality against load, but rely on local recency eviction without modeling tool-dependent revisit hazards or DRAM/SSD tier differentials. In Vesta's PD-disaggregated experiments, queueing-aware routing lowers mean TTFT by $14.5$--$18.1\%$ at matched request rates while leaving sustainable throughput nearly unchanged~\cite{zou2026vesta}, indicating that routing alone hits a capacity ceiling when cache residency is uncoordinated. Conversely, retention-focused systems including CacheWise~\cite{tiwari2026cachewise}, TripleKV~\cite{jaiswal2026triplekv}, Continuum~\cite{li2025continuum}, and CoRE/APP~\cite{ling2026core} improve single-node or pooled cache utility, but do not feed tiered reload costs into multi-instance routing or link-congestion control. Closing this loop requires driving both decisions from one shared cost model.

\begin{table}[t]
\centering
\footnotesize
\caption{Comparison of representative LLM serving systems for disaggregated multi-turn agentic workloads ($\yes$: supported, $\partly$: partially supported, $\no$: not addressed; \textsuperscript{a}decode-pool routing only).}
\label{tab:related_gap}
\setlength{\tabcolsep}{6.0pt}
\begin{tabular}{@{}lcccccc@{}}
\toprule
\textbf{System} & \textbf{\shortstack{Multi-Inst.\\Routing}} & \textbf{\shortstack{Remote\\KV Read}} & \textbf{\shortstack{Queueing\\Externality}} & \textbf{\shortstack{Revisit-Aware\\Eviction}} & \textbf{\shortstack{DRAM/SSD\\Tiering}} & \textbf{\shortstack{Coupled\\Loop}} \\
\midrule
Mooncake~\cite{qin2025mooncake}        & $\yes$ & $\yes$ & $\no$  & $\no$  & $\partly$ & $\no$ \\
DualMap~\cite{yuan2026dualmap}         & $\yes$ & $\no$  & $\no$  & $\no$  & $\no$     & $\no$ \\
LMetric~\cite{zhang2026lmetric}        & $\yes$ & $\no$  & $\no$  & $\no$  & $\no$     & $\no$ \\
Vesta~\cite{zou2026vesta}              & $\yes$ & $\yes$ & $\yes$ & $\no$  & $\no$     & $\no$ \\
CacheWise~\cite{tiwari2026cachewise}   & $\no$  & $\no$  & $\no$  & $\yes$ & $\no$     & $\no$ \\
TripleKV~\cite{jaiswal2026triplekv}    & $\no$  & $\no$  & $\no$  & $\yes$ & $\yes$    & $\no$ \\
CoRE + APP~\cite{ling2026core}         & $\no$  & $\yes$ & $\no$  & $\yes$ & $\partly$ & $\no$ \\
BalanceRoute~\cite{bu2026balanceroute} & $\partly$\textsuperscript{a} & $\no$ & $\yes$ & $\no$ & $\no$ & $\no$ \\
\midrule
\textbf{This work}                     & $\yes$ & $\yes$ & $\yes$ & $\yes$ & $\yes$    & $\yes$ \\
\bottomrule
\end{tabular}
\end{table}

\section{Problem Formulation}
\label{sec:formulation}

Consider a disaggregated prefill pool of $N$ homogeneous instances $\mathcal{I} = \{1, \dots, N\}$. Each instance $i \in \mathcal{I}$ manages two host storage tiers, $\ell \in \{\DRAM, \SSD\}$, with token capacities $M_{i,\DRAM}$ and $M_{i,\SSD}$, alongside a local prefill engine (chunked continuous batching with per-step token budget $B$), a local host-to-accelerator channel, an SSD channel, and full-duplex network ingress and egress links.

Each arriving request $r$ at time $t_r$ belongs to session $s(r)$ and carries prompt length $n_r$ tokens, prefix-ordered KV blocks $(b_1, \dots, b_{m_r})$, a reusable prefix upper bound $\bar{h}_r \le n_r - 1$ defined by the longest common prefix with prior turns (reflecting any context compaction or edits), an optional cross-session shared prefix group $g(r)$, and a tool or inter-turn gap class $k(r)$.

\paragraph{Decision Variables.}
The scheduler controls two coupled sets of online decisions:
\begin{enumerate}[leftmargin=1.5em,itemsep=1pt]
    \item \emph{Request routing} $x_r = (i, \sigma)$, choosing an executing prefill instance $i \in \mathcal{I}$ and a KV source $\sigma \in (\mathcal{I} \times \{\DRAM, \SSD\}) \cup \{\emptyset\}$, where $\sigma = (j, \ell)$ loads the reachable prefix from tier $\ell$ of host $j$ and $\sigma = \emptyset$ recomputes the prompt from scratch.
    \item \emph{Tiered KV residency} $y_{b,i,\ell}(t) \in \{0, 1\}$, indicating whether block $b$ resides in tier $\ell$ of instance $i$ at time $t$.
\end{enumerate}

\paragraph{Objective and Constraints.}
For an offered arrival rate $\lambda$ (requests/s), our goal is to maximize sustainable request throughput under tail-TTFT, full-completion, per-tier capacity, and prefix-closure constraints:
\begin{align}
    \max_{x,\, y} \quad & \lambda \label{eq:obj} \\
    \text{s.t.} \quad
    & \mathrm{P95}\bigl(\TTFT_r(x, y)\bigr) \le \Tslo, \label{eq:slo} \\
    & \sum_{i \in \mathcal{I},\, \sigma} \mathbb{I}\bigl[x_r = (i, \sigma)\bigr] = 1, \qquad \forall r, \label{eq:complete} \\
    & \sum_{b} s_b \, y_{b,i,\ell}(t) \le M_{i,\ell}, \qquad \forall i \in \mathcal{I},\; \ell \in \{\DRAM, \SSD\},\; \forall t, \label{eq:cap} \\
    & h_r(x, y) \le \bar{h}_r \;\text{ and }\; \forall b \in \mathrm{prefix}(r, h_r), \;\; y_{b, j, \ell}(t_r) = 1 \text{ when } \sigma = (j, \ell). \label{eq:prefix}
\end{align}
Constraint~\eqref{eq:complete} requires every request to execute to completion without admission dropping. Constraint~\eqref{eq:prefix} enforces prefix-closed reuse: a cached block contributes to $h_r$ only if all earlier blocks in the prompt are also resident and unmodified. When request $r$ executes via $(i, \sigma)$, its TTFT combines compute queue wait $W_i$, link-contended KV load latency $L_{i,\sigma}(h_r)$, and incremental prefill execution $C(n_r - h_r, n_r)$:
\begin{equation}
    \TTFT_r = \max\!\bigl(W_i,\, L_{i,\sigma}(h_r)\bigr) + C(n_r - h_r, n_r). \label{eq:ttft_def}
\end{equation}

\paragraph{Online Decomposition.}
Solving~\eqref{eq:obj}--\eqref{eq:prefix} offline is infeasible because session arrivals, tool delays, and context edits are unknown in advance. Under work conservation across $N$ prefill instances, sustainable throughput satisfies $\lambda_{\max} \lesssim N / \mathbb{E}[S_r]$, where $S_r = L_{i,\sigma}^0(h_r) + C(n_r - h_r, n_r)$ denotes the direct uncontended transfer and compute work consumed by request $r$. Sharing the cost primitives of~\eqref{eq:ttft_def}, we decompose the control loop into two online subproblems:
\begin{itemize}[leftmargin=1.5em,itemsep=2pt]
    \item \textbf{Subproblem A (Per-Request Routing):} Given current residency $y(t_r)$ and queue/channel states, select $(i, \sigma)$ to minimize direct service work $S_{i,\sigma}$ while keeping tail TTFT within $\Tslo$, either through a latency-headroom constraint or through a congestion price on excess service work.
    \item \textbf{Subproblem B (Tiered Retention):} Upon KV insertion or tier overflow, retain in DRAM, demote to SSD, or evict entries according to expected future compute savings per token, directly reducing $\mathbb{E}[S_r]$ for subsequent arrivals.
\end{itemize}

\section{Closed-Loop System Design}
\label{sec:design}

\subsection{Architecture Overview}

Figure~\ref{fig:architecture} shows the system architecture. Two online decision planes interact through a \emph{Global KV Directory and Cluster Telemetry} store and a \emph{Calibration and Reliability Monitor}:

\begin{figure}[t]
    \centering
    \includegraphics[width=\linewidth]{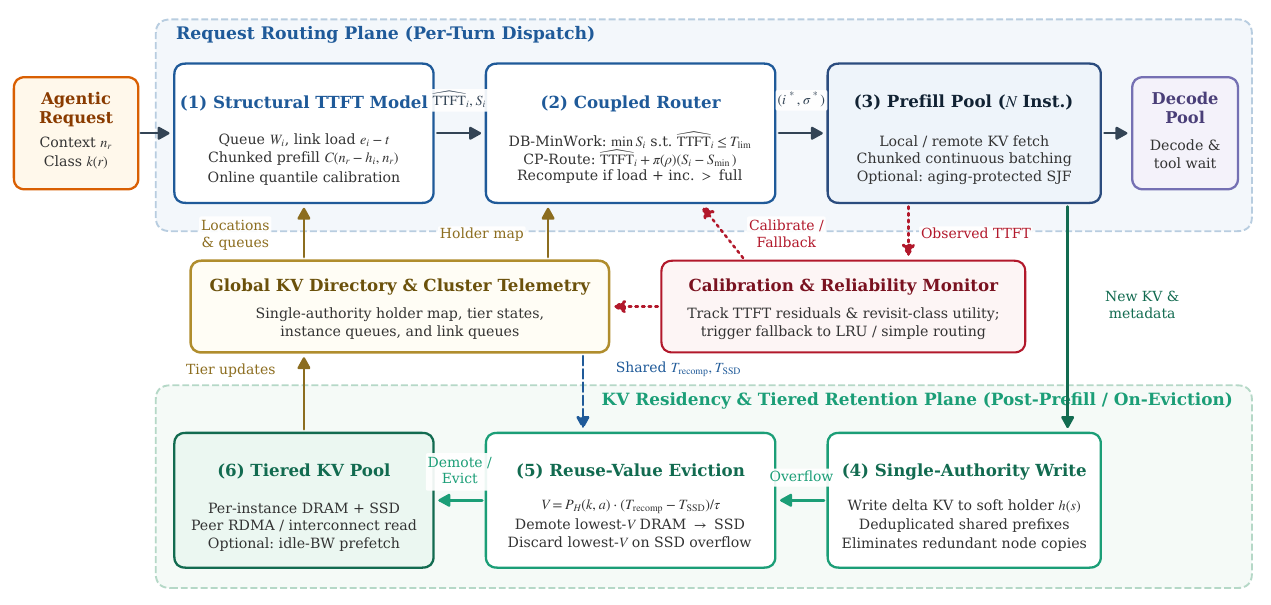}
    \caption{Closed-loop control architecture coupling per-turn request routing (top) and post-prefill KV residency and tiered retention (bottom) through a shared structural TTFT cost model, global directory, and reliability monitor.}
    \label{fig:architecture}
\end{figure}

\begin{enumerate}[leftmargin=1.5em,itemsep=2pt]
    \item \textbf{Request Routing Plane:} For each arriving request $r$, the router looks up the longest reachable prefix in the directory (preferring the session's own entry and falling back to any shared group prefix), evaluates every candidate instance with the \emph{Structural TTFT Cost Model}, and dispatches $(i^*, \sigma^*)$ via \textsc{DB-MinWork} or \textsc{CP-Route}.
    \item \textbf{KV Residency and Tiered Retention Plane:} After prefill completes, newly produced KV deltas are written to a single authoritative \emph{soft holder} $h(s)$, avoiding cross-node duplication. On DRAM overflow, \emph{Reuse-Value Eviction} scores resident entries using the cost model's recomputation and SSD-read primitives, demoting the lowest-value entry to SSD when SSD retrieval remains faster than recomputation (and evicting the lowest-value SSD entry on SSD overflow). Updated tier locations become immediately visible to later routing lookups.
    \item \textbf{Calibration and Reliability Loop:} Completed requests feed observed TTFT back to the monitor, which updates per-regime quantile calibration factors and tracks predictor error, telemetry staleness, and revisit-class hit utility, switching to LRU eviction or simplified routing when degradation thresholds are crossed.
\end{enumerate}

\subsection{Structural TTFT Cost Model and Online Calibration}
\label{sec:cost_model}

The cost model serves two roles: ordering candidate instances accurately during per-request dispatch, and producing calibrated tail-TTFT estimates for deadline gating and capacity assessment.

\paragraph{Chunked Prefill Compute Time.}
For a prompt of total length $n$ tokens with $u = n - h$ uncached tokens executed under chunked continuous batching with step token budget $B$, prefill compute duration is:
\begin{equation}
    C(u, n) = c_0 \max\!\left(1, \left\lceil \frac{u}{B} \right\rceil\right) + \frac{u}{v}\left(1 + \alpha \frac{n}{10^5}\right), \label{eq:comp}
\end{equation}
where $c_0$ is the per-step scheduling and launch overhead, $v$ is the base uncached token throughput, and $\alpha$ captures the linear growth in per-token attention time per $100\text{K}$ context tokens.

\paragraph{Queueing Backlog and Multi-Channel KV Transfer.}
At arrival time $t$, the expected compute queue wait $W_i(t)$ on instance $i$ equals the remaining duration of its active batch step plus the remaining prefill compute work of queued requests assigned to $i$:
\begin{equation}
    W_i(t) = \max\!\bigl(0,\, t_{\mathrm{step\_end},i} - t\bigr) + \sum_{q \in \mathcal{Q}_i} C(u_q^{\mathrm{rem}}, n_q). \label{eq:wait}
\end{equation}
When worker heartbeats arrive periodically every $\Delta_{\mathrm{stale}} > 0$ seconds, the router maintains a local shadow backlog by adding the predicted compute work of requests it dispatches between heartbeats to the latest snapshot.

Dividing transferred bytes by static link bandwidth~\cite{qin2025mooncake} underestimates transfer latency under bursty remote reads. Instead, we track per-channel completion timestamps across three serialized resources: the source host's SSD channel $t_{\mathrm{ssd},j}$, the source host's network egress link $t_{\mathrm{eg},j}$, and the destination host's memory/network ingress channel $t_{\mathrm{in},i}$. Fetching $h$ prefix tokens ($b = h \cdot \beta_{\mathrm{kv}}$ bytes) from tier $\ell$ on host $j$ to instance $i$ finishes at ready time $e_i$:
\begin{align}
    t_{\mathrm{stage}} &=
    \begin{cases}
        \max(t,\, t_{\mathrm{ssd},j}) + b / \mathrm{BW}_{\mathrm{ssd}}, & \text{if } \ell = \SSD, \\
        t, & \text{if } \ell = \DRAM,
    \end{cases} \label{eq:stage} \\
    e_i &=
    \begin{cases}
        \max(t_{\mathrm{stage}},\, t_{\mathrm{in},i}) + b / \mathrm{BW}_{\mathrm{local}}, & \text{if } j = i, \\
        \max(t_{\mathrm{stage}},\, t_{\mathrm{in},i},\, t_{\mathrm{eg},j}) + b / \mathrm{BW}_{\mathrm{remote}}, & \text{if } j \neq i.
    \end{cases} \label{eq:ready}
\end{align}

\paragraph{Wait--Load Overlap and Dynamic Recomputation Crossover.}
Because KV loading proceeds concurrently while earlier requests run on the accelerator, predicted TTFT on candidate $i$ is:
\begin{equation}
    \predTTFT_i = \max\!\bigl(W_i(t),\, e_i - t\bigr) + C(n_r - h_i, n_r). \label{eq:pred_ttft}
\end{equation}
Fetching cached KV is not always faster than recomputing: when a short prefix sits on SSD or behind a congested link, transfer plus incremental prefill can exceed full recomputation. Whenever $(e_i - t) + C(n_r - h_i, n_r) > C(n_r, n_r)$, the cost model discards the cached path on candidate $i$ by setting $h_i \leftarrow 0$ and $e_i \leftarrow t$. The direct uncontended service work of candidate $i$ is $S_i = C(n_r - h_i, n_r) + L_{i,\sigma_i}^0(h_i)$, where $L_{i,\sigma_i}^0(h_i) = \mathbb{I}[\ell_i = \SSD]\, b/\mathrm{BW}_{\mathrm{ssd}} + b/\mathrm{BW}_{\mathrm{loc/rem}}$ sums the raw transfer durations across active channels.

\paragraph{Online Quantile Calibration.}
Step-level execution jitter, chunk boundaries, and heartbeat delays can bias tail-latency quantiles even when relative candidate ordering remains accurate. To correct tail bias without disturbing routing order, the monitor estimates a multiplicative quantile factor $q_{\mathrm{cal}} = \mathrm{P95}(\TTFT_{\mathrm{obs}}) / \mathrm{P95}(\predTTFT)$ from recent windows per load regime and scales predicted P95 estimates accordingly.

\subsection{Coupled Request Routing}
\label{sec:routing}

Given $(\predTTFT_i, S_i)$ for each instance $i \in \mathcal{I}$, we define two routing policies (Algorithm~\ref{alg:routing}).

\begin{algorithm}[t]
\caption{Closed-Loop Per-Request Routing (\textsc{DB-MinWork} and \textsc{CP-Route})}
\label{alg:routing}
\begin{algorithmic}[1]
\Require Request $r$ with context $n_r$, reusable bound $\bar{h}_r$, session $s$, prefix group $g$; mode $\in \{\textsc{DB}, \textsc{CP}\}$.
\State $h_{\mathrm{cur}} \gets \mathrm{HolderMap}[s]$
\For{each instance $i \in \{1, \dots, N\}$}
    \State $(h_i, j_i, \ell_i) \gets \mathrm{LookupBestPrefix}(s, g, \bar{h}_r, i)$ \Comment{Session prefix first, else shared group prefix}
    \State Compute ready time $e_i$ via Eqs.~\eqref{eq:stage}--\eqref{eq:ready} and compute duration $c_i \gets C(n_r - h_i, n_r)$
    \If{$\ell_i \neq \emptyset$ \textbf{and} $(e_i - t) + c_i > C(n_r, n_r)$}
        \State $(h_i, \ell_i, e_i, c_i) \gets (0, \emptyset, t, C(n_r, n_r))$ \Comment{Recomputation crossover}
    \EndIf
    \State $\predTTFT_i \gets \max(W_i(t), e_i - t) + c_i$; \quad $S_i \gets c_i + L_{i,(j_i,\ell_i)}^0(h_i)$
\EndFor
\If{mode $= \textsc{DB}$}
    \State $\mathcal{A} \gets \{i \in \mathcal{I} : \predTTFT_i \le \Tlim\}$
    \If{$\mathcal{A} \neq \emptyset$}
        \State $i^* \gets \arg\min_{i \in \mathcal{A}} S_i$ \Comment{Tie-break within $1\text{ ms}$: $i = h_{\mathrm{cur}}$, then uniform random}
    \Else
        \State $i^* \gets \arg\min_{i \in \mathcal{I}} \predTTFT_i$
    \EndIf
\Else
    \State $S_{\min} \gets \min_{j \in \mathcal{I}} S_j$; \quad $i^* \gets \arg\min_{i \in \mathcal{I}} \bigl[\predTTFT_i + \pi(\rho)(S_i - S_{\min})\bigr]$
\EndIf
\State Advance channel timestamps on $(j_{i^*}, i^*, \ell_{i^*})$, refresh accessed cache entry, and dispatch $r$ to $i^*$.
\end{algorithmic}
\end{algorithm}

\paragraph{Policy F: Deadline-Bounded Minimum-Work Routing (DB-MinWork).}
\textsc{DB-MinWork} directly implements Subproblem~A using a single parameter: a routing latency threshold $\Tlim$ (set by default to $\Tlim = 0.5\,\Tslo = 1.5\text{ s}$ to reserve headroom for prediction noise and arrival bursts). Define the admissible candidate set $\mathcal{A} = \{i \in \mathcal{I} : \predTTFT_i \le \Tlim\}$. Whenever $\mathcal{A} \neq \emptyset$, the router picks the admissible candidate that consumes the least direct service work:
\begin{equation}
    i^* = \arg\min_{i \in \mathcal{A}} S_i. \label{eq:db_minwork}
\end{equation}
When $\mathcal{A} = \emptyset$, every candidate exceeds $\Tlim$, and the router falls back to $i^* = \arg\min_{i \in \mathcal{I}} \predTTFT_i$ to limit SLO violations. This rule produces three distinct regimes: (i)~if the session's holder $h(s)$ can finish within $\Tlim$, execution stays local and avoids cross-node KV traffic even when an idle peer offers a slightly smaller TTFT; (ii)~if queueing on $h(s)$ pushes $\predTTFT_{h(s)} > \Tlim$, execution offloads to the lowest-work peer within $\Tlim$ (typically via remote DRAM read); and (iii)~under heavy cluster load where $\mathcal{A} = \emptyset$, dispatch reverts to greedy minimum-TTFT.

\paragraph{Policy P: Congestion-Priced Routing (CP-Route).}
Following Vesta~\cite{zou2026vesta}, \textsc{CP-Route} prices the queueing externality of extra service work continuously as a function of smoothed pool utilization $\rho \in [0, 0.97]$:
\begin{equation}
    i^* = \arg\min_{i \in \mathcal{I}} \Bigl[\predTTFT_i + \pi(\rho)\bigl(S_i - S_{\min}\bigr)\Bigr], \qquad
    \pi(\rho) = \min\!\left(\pi_{\max},\; \frac{\rho}{1 - \rho}\sqrt{C_{\mathrm{Erl}}(N, \rho)}\right), \label{eq:cp_route}
\end{equation}
where $S_{\min} = \min_{j \in \mathcal{I}} S_j$, $C_{\mathrm{Erl}}(N, \rho)$ is the $M/M/N$ Erlang-C waiting probability, and $\pi_{\max} = 2.0$. At light load ($\rho \to 0$), $\pi(\rho) \to 0$ and \textsc{CP-Route} minimizes individual TTFT; as utilization rises, $\pi(\rho)$ penalizes remote-fetch overhead and concentrates execution back onto local holders.

\paragraph{Holder-First Randomized Tie-Breaking.}
On cold starts or idle clusters, multiple candidates often tie within $1\text{ ms}$. Breaking ties by lowest instance index skews cold-session placement toward low-numbered nodes and degrades cluster balance. Both policies break ties within $1\text{ ms}$ by preferring the current holder $h(s)$ first and choosing uniformly at random among remaining tied instances.

\subsection{Single-Authority Residency and Reuse-Value Tiered Retention}
\label{sec:retention}

\paragraph{Single-Authority Soft-Holder Residency.}
Caching persistent local copies on every remote execution would duplicate active prefixes across nodes and shrink effective cluster cache capacity by up to $N\times$~\cite{ling2026core,zou2026vesta}. Each session $s$ therefore keeps one authoritative copy on a \emph{soft holder} $h(s)$, initialized to the instance that executes its first turn. When a later turn runs remotely on $i^* \neq h(s)$, $i^*$ streams the prefix from $h(s)$ into temporary execution buffers without retaining a local copy, and writes only the newly generated KV delta back to $h(s)$. Unlike static hash ownership~\cite{zou2026vesta}, ownership transfers automatically ($h(s) \leftarrow i^*$) once $s$ has been evicted from both DRAM and SSD on its previous holder. Cross-session shared prefixes (such as common system prompts or repository headers) are likewise stored as single deduplicated entries in the shared pool and indexed by group key.

\paragraph{Hazard-Conditioned Revisit Probability.}
Let $F_k(a)$ denote the empirical cumulative distribution function of inter-turn idle gaps for class $k$, counting terminated turns as $+\infty$ in the denominator so that session completion is reflected directly. Given that an entry of class $k$ has remained idle for age $a = \max(0, t - t_{\mathrm{last}})$ (where $t_{\mathrm{last}}$ records the turn completion or last-hit timestamp), the conditional probability that the session returns within lookahead horizon $H$ (default $H = 60\text{ s}$) is:
\begin{equation}
    P_H(k, a) = \Pr\!\bigl(\tau_{\mathrm{gap}} \le a + H \mid \tau_{\mathrm{gap}} > a,\; k\bigr) = \frac{F_k(a + H) - F_k(a)}{1 - F_k(a)}. \label{eq:revisit_prob}
\end{equation}
When the serving gateway receives tool-call metadata, $k$ maps to tool categories (e.g., search, test, build). When tool labels are absent, as in anonymized traces such as AgentX, $k$ is assigned from the session's preceding inter-turn gap (fast $< 3\text{ s}$, medium $3$--$30\text{ s}$, slow $\ge 30\text{ s}$, and first-turn unknown). Evaluating $P_H(k, a)$ takes $O(1)$ time via a per-class table indexed over logarithmic age buckets ($0, 2, 5, 10, \dots, 2560\text{ s}$). For deduplicated cross-session shared prefixes, revisit probability is estimated from observed hit rate as $P_H(\mathrm{prefix}) = \min\!\bigl(1,\, H \cdot \mathrm{hits} / \max(H, t - t_{\mathrm{born}})\bigr)$.

\paragraph{Expected-Savings-Per-Token Valuation and Tiered Eviction.}
A resident entry $e$ holding $\tau$ tokens is valued by its expected compute-time savings per token relative to SSD reload:
\begin{equation}
    V(e) = \frac{P_H(k, a) \cdot \max\!\bigl(\varepsilon,\, C(\tau, \tau) - L_{\SSD}(\tau)\bigr)}{\tau}, \label{eq:value}
\end{equation}
where $C(\tau, \tau)$ is the full recomputation time from~\eqref{eq:comp}, $L_{\SSD}(\tau) = \tau \beta_{\mathrm{kv}} / \mathrm{BW}_{\mathrm{ssd}}$ is the uncontended SSD read duration, and $\varepsilon = 10^{-3}\text{ s}$. Multiplying $V(e)$ by a cluster-wide congestion scalar $1 + \pi(\rho)$ does not alter victim ordering across entries and is therefore omitted.

\begin{algorithm}[t]
\caption{Single-Authority Placement and Reuse-Value Tiered Eviction}
\label{alg:retention}
\begin{algorithmic}[1]
\Require Completed request $r$ of session $s$ on executor $i$, KV length $\tau$, completion time $t_{\mathrm{fin}}$, class $k$.
\State $h \gets \mathrm{HolderMap}[s]$
\If{$h = \emptyset$ \textbf{or} $s \notin \DRAM_h \cup \SSD_h$}
    \State $h \gets i$; \quad $\mathrm{HolderMap}[s] \gets i$ \Comment{Soft-holder assignment or takeover after full eviction}
\EndIf
\State Insert or update $e_s = (\tau, t_{\mathrm{fin}}, k)$ in $\DRAM_h$ (removing any prior copy in $\SSD_h$).
\While{$\mathrm{Used}(\DRAM_h) > M_{h,\DRAM}$}
    \State $v \gets \arg\min_{x \in \DRAM_h \setminus \{s\}} V(x)$ \Comment{Eq.~\eqref{eq:value}, or LRU if monitor flags label degradation}
    \If{$M_{h,\SSD} > 0$ \textbf{and} $C(\tau_v, \tau_v) > L_{\SSD}(\tau_v)$}
        \State Demote $v$ from $\DRAM_h$ to $\SSD_h$
        \While{$\mathrm{Used}(\SSD_h) > M_{h,\SSD}$}
            \State $w \gets \arg\min_{x \in \SSD_h} V(x)$; \quad Evict $w$ from $\SSD_h$ and update directory
        \EndWhile
    \Else
        \State Evict $v$ directly and clear directory entry
    \EndIf
\EndWhile
\end{algorithmic}
\end{algorithm}

Algorithm~\ref{alg:retention} details placement and tiered eviction. When an insertion or update overflows $\DRAM_h$, the lowest-value entry $v \neq s$ is selected. If an SSD tier is configured and reloading $v$ from SSD is faster than recomputing it ($C(\tau_v, \tau_v) > L_{\SSD}(\tau_v)$), $v$ is demoted to $\SSD_h$; otherwise it is discarded directly to avoid unprofitable SSD writes. When $\SSD_h$ overflows, the entry with minimum $V$ in $\SSD_h$ is evicted. In block-managed engines, suffixes invalidated by context rewriting are reclaimed first and intra-session blocks are evicted strictly from tail to head so that prefix continuity is preserved~\cite{ling2026core}.

\subsection{Conditional Enhancements and Operational Safeguards}
\label{sec:enhancements}

We include two workload-gated enhancements and explicit operational fallback rules:
\begin{itemize}[leftmargin=1.5em,itemsep=2pt]
    \item \textbf{Idle-Bandwidth SSD-to-DRAM Prefetching:} Upon turn completion, a timer is set at $0.35 \times \mathrm{median}_k$ for class $k$. When triggered, the session's entry is prefetched from SSD into DRAM only if (i)~it still resides in SSD, (ii)~the host SSD channel backlog does not exceed $0.5\text{ s}$, avoiding contention with demand reads, and (iii)~its value $V$ exceeds that of the DRAM victim it would displace.
    \item \textbf{Aging-Protected Shortest-Remaining-Work Scheduling:} Inside each prefill instance, ready requests can be ordered by $w_{\mathrm{rem}} - \gamma_{\mathrm{age}} (t - t_{\mathrm{arr}})$ with $\gamma_{\mathrm{age}} = 0.3$ rather than FCFS, letting short warm turns bypass multi-chunk cold prefills without starving older requests.
    \item \textbf{Health Monitoring and Automatic Fallback:} The monitor tracks predictor calibration error, heartbeat staleness, and the hit-utility differential between value eviction and a shadow LRU queue. Retention reverts automatically to LRU if revisit-class utility drops below shadow LRU. Routing reverts to affinity-within-SLO dispatch if P95 prediction error exceeds $30\%$ or telemetry staleness exceeds $2\text{ s}$, and any remote KV fetch exceeding $2\times$ its predicted transfer time or failing validation aborts to local recomputation.
\end{itemize}

\section{Evaluation}
\label{sec:eval}

\subsection{Experimental Methodology and Workloads}
\label{sec:methodology}

\paragraph{Discrete-Event Prefill-Pool Simulator.}
We evaluate all policies in a continuous-time discrete-event simulator of an $N$-instance disaggregated prefill pool. The simulator models chunked continuous batching ($B = 8{,}192$ tokens), per-step fixed overhead, context-length attention scaling, serialized queueing on per-node SSD, egress, and ingress channels, DRAM/SSD capacity limits, and LCP-bounded prefix reuse. An 8-check automated self-test verifies deterministic reproducibility, DRAM and SSD capacity invariants, cache-accounting conservation, analytical TTFT agreement on cold and warm requests, $M/D/1$ queueing delay within $3\%$ of theory, and symmetric load distribution across tied instances.

Table~\ref{tab:params} summarizes default parameters. Per-token KV footprint is $70{,}272\text{ B}$, matching a 61-layer DeepSeek-V3-class MLA model ($61 \times 576 \times 2\text{ B}$~\cite{deepseek2024v3}). We test a 3-instance pool (\textbf{3P}) and an 8-instance pool (\textbf{8P}) under a tail SLO of $\TTFT\ \mathrm{P95} \le 3.0\text{ s}$.

\begin{table}[t]
\centering
\footnotesize
\caption{Default cluster, hardware, and simulation parameters.}
\label{tab:params}
\setlength{\tabcolsep}{6pt}
\begin{tabularx}{\linewidth}{@{}llX@{}}
\toprule
\textbf{Parameter} & \textbf{Default Value} & \textbf{Description / Basis} \\
\midrule
Prefill instances $N$ & $3$ (3P), $8$ (8P) & Disaggregated prefill pool size \\
Base prefill throughput $v$ & $30{,}000\text{ tok/s}$ & Uncached token rate per instance \\
Context scaling $\alpha$ & $0.20$ per $100\text{K}$ tok & Linear per-token attention growth with context length \\
Chunk budget $B$ / step fixed $c_0$ & $8{,}192\text{ tok}$ / $0.03\text{ s}$ & Chunked continuous batching parameters \\
KV footprint $\beta_{\mathrm{kv}}$ & $70{,}272\text{ B/tok}$ & DeepSeek-V3-class MLA ($61 \times 576 \times 2\text{ B}$) \\
Effective bandwidths & $40$ / $15$ / $6\text{ GB/s}$ & Local DRAM / Remote interconnect / Local SSD \\
Cache capacity per instance & $5\text{M}$ DRAM, $15\text{M}$ SSD & Token capacity per prefill host \\
TTFT SLO $\Tslo$ / routing $\Tlim$ & $3.0\text{ s}$ / $1.5\text{ s}$ & Tail P95 target; default $\Tlim = 0.5\,\Tslo$ \\
Revisit horizon $H$ & $60\text{ s}$ & Conditional revisit lookahead window \\
Decode pace ($\TPOT$) & $0.03\text{ s/tok}$ & Schedules next-turn tool onset after generation \\
\bottomrule
\end{tabularx}
\end{table}

\paragraph{Workloads.}
We evaluate two multi-turn agentic workloads:
\begin{enumerate}[leftmargin=1.5em,itemsep=2pt]
    \item \textbf{Synthetic Agentic Workload:} Sessions arrive as a Poisson process with geometric turn counts (mean $20$ turns, capped at $150$), drawn across $200$ Zipf-distributed users ($\alpha = 0.9$) and $12$ Zipf-distributed prefix groups sharing an $8\text{K}$-token prefix. Initial prompts follow $8\text{K} + \mathrm{LogNormal}(\ln 16\text{K}, 0.7)$ (capped at $128\text{K}$ total) and grow each turn by median $1.2\text{K}$ new input tokens plus generated output (median $300$ tokens). Crossing $200\text{K}$ tokens triggers context compaction, invalidating cached suffixes beyond the $8\text{K}$ shared prefix. Inter-turn tool delays come from three log-normal classes: fast ($35\%$, median $7\text{ s}$), medium ($45\%$, median $25\text{ s}$), and slow ($20\%$, median $110\text{ s}$).
    \item \textbf{AgentX Real Coding Sessions:} Extracted from the public SemiAnalysis Claude Code dataset (\texttt{cc-traces-weka-062126}, $98{,}827$ requests)~\cite{semianalysis2026agentx}. Consecutive turns are compared block-by-block to obtain exact LCP reuse bounds under real history edits and truncations; idle gaps $> 30\text{ min}$ split sessions, and sub-agents become separate sessions sharing group prefixes. Because raw traces reach nearly $1\text{M}$ tokens (over $30\text{ s}$ cold prefill at $v = 30\text{K}\text{ tok/s}$), formal runs use sessions with maximum context $\le 200\text{K}$ tokens ($9{,}491$ sessions, $46{,}217$ requests), partitioned 50/50 by deterministic trace hash. Training split \texttt{split=0} ($4{,}782$ sessions) is used solely to tabulate $P_{60}(k, a)$ and tune $\Tlim$, whereas held-out \texttt{split=1} ($4{,}709$ sessions, $22{,}714$ requests, $92.9\%$ ideal reuse, median context $62.5\text{K}$, P95 $156.3\text{K}$, inter-turn gap P50/P90/P99 $= 1.8/22.3/344.3\text{ s}$) is used exclusively for evaluation. Revisit class $k$ is inferred online from the previous inter-turn gap.
\end{enumerate}

\paragraph{Metrics and Seed Separation.}
Our primary metric is \emph{sustainable request capacity}: the highest offered arrival rate $\lambda^*$ (located via 6-step binary search after exponential bracketing) maintaining steady-state $\TTFT\ \mathrm{P95} \le 3.0\text{ s}$ after a $5{,}400\text{ s}$ warmup ($T = 10{,}800\text{ s}$ on synthetic; $T = 21{,}600\text{ s}$ with steady-state active-session initialization on AgentX). Unfinished requests already waiting past $\Tslo$ at simulation end count as SLO violations, and any run whose compute or channel backlog exceeds $60\text{ s}$ is marked overloaded. Tuning experiments use seeds $21$--$28$; formal capacity runs use disjoint seeds $31$--$35$ (3P/8P synthetic) and $31$--$38$ (3P AgentX); sensitivity and robustness sweeps use seeds $31$--$33$; and TTFT predictor tests calibrate on seeds $51$--$56$ and evaluate on seeds $41$--$48$.

\paragraph{Compared Policies.}
We compare $12$ policies covering local-cache baselines, shared-pool baselines, controlled ablations, and our closed-loop variants:
\textbf{A}~(\emph{Least-Loaded + Local}, LRU),
\textbf{B}~(\emph{User-Sticky + Local}, LRU),
\textbf{C}~(\emph{Least-Loaded + Shared Pool}, LRU),
\textbf{D}~(\emph{Min-TTFT + Shared Pool}, LRU; Mooncake-style greedy baseline),
\textbf{D1}~(\emph{Min-TTFT + Shared Pool + Value Eviction}),
\textbf{E}~(\emph{DB-MinWork + LRU}),
\textbf{F}~(\emph{DB-MinWork + Value Eviction}),
\textbf{G}~(\emph{F + Idle Prefetch + Aging SJF}), and
\textbf{P}~(\emph{CP-Route + Value Eviction}).
We also include three routing-score reference points within the same simulator: \textbf{L}~(LMetric multiplicative score~\cite{zhang2026lmetric}, originally designed for PD-colocated serving, with local cache), \textbf{M}~(DualMap dual-hash candidate selection~\cite{yuan2026dualmap}, local cache), and \textbf{V}~(Vesta congestion-priced routing with static hash holder and LRU~\cite{zou2026vesta}).

\subsection{End-to-End Sustainable Capacity and Latency}
\label{sec:end2end}

\begin{figure}[t]
    \centering
    \includegraphics[width=\linewidth]{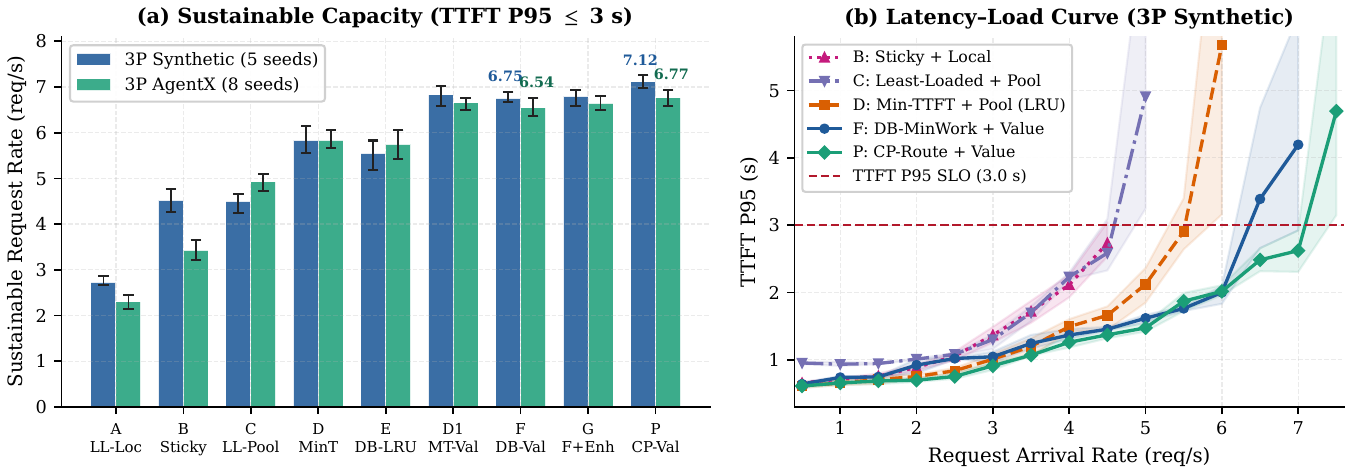}
    \caption{(a)~Sustainable request capacity across policies on 3P Synthetic and 3P AgentX workloads (error bars show min--max across evaluation seeds). (b)~TTFT P95 versus arrival rate on 3P Synthetic (shaded bands show min--max across 3 seeds; dashed line indicates the $3.0\text{ s}$ SLO).}
    \label{fig:capacity_curves}
\end{figure}

Table~\ref{tab:main_results} reports sustainable capacity, token hit rate, and cross-node read fraction across all $12$ policies, and Figure~\ref{fig:capacity_curves} plots 3P capacity alongside latency--load curves.

\begin{table}[t]
\centering
\footnotesize
\caption{Sustainable request capacity (req/s at $\TTFT\ \mathrm{P95} \le 3\text{ s}$, mean $\pm$ SD), token hit rate (Hit), and cross-node read fraction (Rem.) on 3P Synthetic (5 seeds), 3P AgentX held-out split (8 seeds), and 8P Synthetic (5 seeds). Bold highlights our closed-loop policies (\textbf{F} and \textbf{P}).}
\label{tab:main_results}
\setlength{\tabcolsep}{3.2pt}
\resizebox{\linewidth}{!}{%
\begin{tabular}{@{}ll rrr rrr rrr@{}}
\toprule
& & \multicolumn{3}{c}{\textbf{3P Synthetic}} & \multicolumn{3}{c}{\textbf{3P AgentX (Held-Out)}} & \multicolumn{3}{c}{\textbf{8P Synthetic}} \\
\cmidrule(lr){3-5} \cmidrule(lr){6-8} \cmidrule(lr){9-11}
\textbf{ID} & \textbf{Policy} & \textbf{Cap.\ (req/s)} & \textbf{Hit} & \textbf{Rem.} & \textbf{Cap.\ (req/s)} & \textbf{Hit} & \textbf{Rem.} & \textbf{Cap.\ (req/s)} & \textbf{Hit} & \textbf{Rem.} \\
\midrule
A  & Least-Loaded + Local       & $2.73 \pm 0.09$ & 85.5\% & 0.0\%  & $2.30 \pm 0.08$ & 85.5\% & 0.0\%  & $1.23 \pm 0.19$ & 71.1\% & 0.0\% \\
B  & User-Sticky + Local        & $4.53 \pm 0.21$ & 93.9\% & 0.0\%  & $3.43 \pm 0.14$ & 93.8\% & 0.0\%  & $8.20 \pm 0.18$ & 94.4\% & 0.0\% \\
C  & Least-Loaded + Pool (LRU)  & $4.50 \pm 0.16$ & 93.0\% & 61.3\% & $4.92 \pm 0.11$ & 92.9\% & 53.4\% & $11.25 \pm 0.16$ & 91.8\% & 77.8\% \\
D  & Min-TTFT + Pool (LRU)      & $5.83 \pm 0.26$ & 93.1\% & 30.2\% & $5.83 \pm 0.12$ & 93.0\% & 24.0\% & $16.28 \pm 0.38$ & 92.3\% & 41.9\% \\
\midrule
L  & LMetric-score (local)      & $5.02 \pm 0.14$ & 92.0\% & 0.0\%  & $4.20 \pm 0.08$ & 91.4\% & 0.0\%  & \multicolumn{1}{c}{\no} & \multicolumn{1}{c}{\no} & \multicolumn{1}{c}{\no} \\
M  & DualMap-score (local)      & $3.53 \pm 0.17$ & 94.0\% & 0.0\%  & $2.75 \pm 0.11$ & 92.2\% & 0.0\%  & \multicolumn{1}{c}{\no} & \multicolumn{1}{c}{\no} & \multicolumn{1}{c}{\no} \\
V  & Vesta-score (hash + LRU)   & $5.88 \pm 0.13$ & 93.2\% & 27.8\% & $5.79 \pm 0.17$ & 93.0\% & 21.4\% & \multicolumn{1}{c}{\no} & \multicolumn{1}{c}{\no} & \multicolumn{1}{c}{\no} \\
\midrule
E  & DB-MinWork + LRU           & $5.55 \pm 0.28$ & 93.0\% & 13.4\% & $5.75 \pm 0.18$ & 93.2\% & 11.6\% & $16.16 \pm 0.15$ & 91.8\% & 19.9\% \\
D1 & Min-TTFT + Value           & $6.83 \pm 0.16$ & 93.4\% & 31.1\% & $6.66 \pm 0.11$ & 92.8\% & 26.3\% & $18.76 \pm 0.40$ & 93.4\% & 42.6\% \\
\textbf{F} & \textbf{DB-MinWork + Value} & $\mathbf{6.75 \pm 0.10}$ & \textbf{93.5\%} & \textbf{13.4\%} & $\mathbf{6.54 \pm 0.13}$ & \textbf{92.9\%} & \textbf{13.6\%} & $\mathbf{18.40 \pm 0.43}$ & \textbf{93.1\%} & \textbf{16.9\%} \\
G  & F + Prefetch + Aging SJF   & $6.80 \pm 0.15$ & 92.8\% & 16.3\% & $6.65 \pm 0.10$ & 92.6\% & 14.9\% & $17.84 \pm 0.37$ & 92.9\% & 19.0\% \\
\textbf{P} & \textbf{CP-Route + Value}   & $\mathbf{7.12 \pm 0.10}$ & \textbf{93.2\%} & \textbf{27.6\%} & $\mathbf{6.77 \pm 0.13}$ & \textbf{92.9\%} & \textbf{22.9\%} & $\mathbf{20.51 \pm 0.52}$ & \textbf{91.9\%} & \textbf{36.7\%} \\
\bottomrule
\end{tabular}}
\end{table}

\paragraph{Capacity Gains on 3P Workloads.}
On the 3P pool, \textbf{F} (\textsc{DB-MinWork} + Value) sustains $6.75\text{ req/s}$ on synthetic sessions and $6.54\text{ req/s}$ on held-out AgentX sessions, improving over sticky local caching (\textbf{B}) by $1.49\times$ and $1.91\times$, over least-loaded shared-pool dispatch (\textbf{C}) by $1.50\times$ and $1.33\times$, and over greedy minimum-TTFT shared-pool routing (\textbf{D}) by $1.16\times$ and $1.12\times$. Congestion-priced \textbf{P} (\textsc{CP-Route} + Value) reaches the highest sustainable throughput on both workloads: $7.12\text{ req/s}$ on 3P synthetic and $6.77\text{ req/s}$ on 3P AgentX ($1.58\times$ and $1.37\times$ over \textbf{C}; $1.22\times$ and $1.16\times$ over \textbf{D}). In Figure~\ref{fig:capacity_curves}(b), \textbf{B} and \textbf{C} cross the $3.0\text{ s}$ P95 threshold around $4.5\text{ req/s}$ and \textbf{D} crosses near $5.8\text{ req/s}$, whereas \textbf{F} and \textbf{P} keep tail latency below SLO up to $6.75$ and $7.12\text{ req/s}$.

\paragraph{Scaling to 8P.}
Expanding the pool to $8$ instances widens the gap over uncoordinated baselines. Least-loaded local caching (\textbf{A}) drops to $1.23\text{ req/s}$ ($71.1\%$ hit rate) as turns scatter across nodes. User-sticky local caching (\textbf{B}) maintains a $94.4\%$ hit rate but stalls at $8.20\text{ req/s}$ due to Zipf user skew (max-to-mean per-instance request load of $1.90$). Least-loaded shared-pool routing (\textbf{C}) balances request counts ($1.02$ max-to-mean ratio) but fetches $77.8\%$ of cached requests across nodes, saturating at $11.25\text{ req/s}$. By contrast, \textbf{F} sustains $18.40\text{ req/s}$ ($2.25\times$ \textbf{B}, $1.64\times$ \textbf{C}, $1.13\times$ \textbf{D}) while keeping cross-node reads at $16.9\%$ and load imbalance at $1.08$, and \textbf{P} reaches $20.51\text{ req/s}$ ($2.50\times$ \textbf{B}, $1.82\times$ \textbf{C}, $1.26\times$ \textbf{D}).

\begin{figure}[t]
    \centering
    \includegraphics[width=\linewidth]{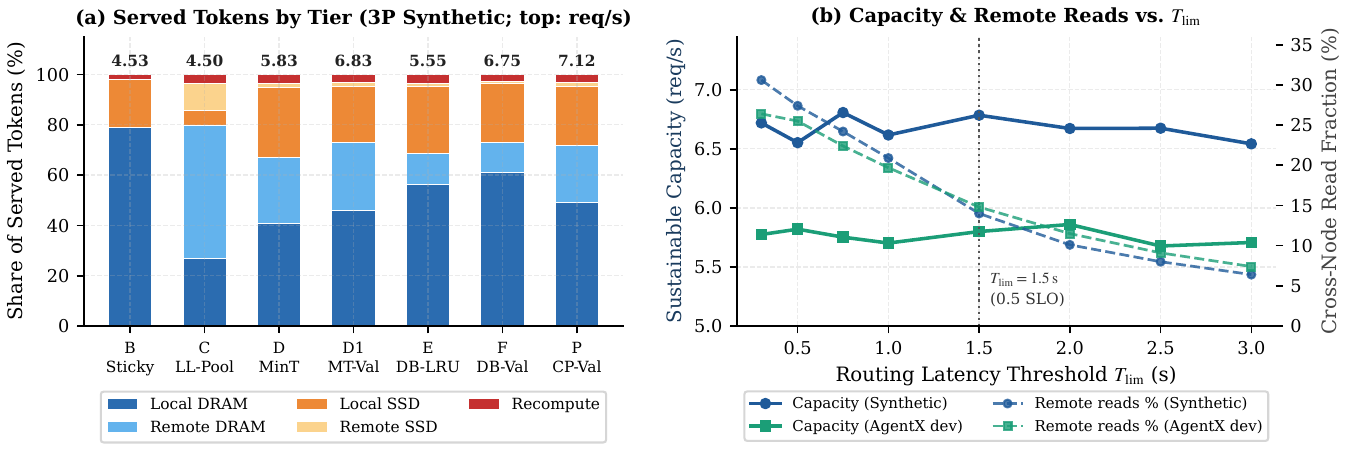}
    \caption{(a)~Distribution of prompt tokens across KV serving tiers at sustainable capacity on 3P Synthetic (numbers above bars show sustainable req/s). (b)~Effect of the \textsc{DB-MinWork} threshold $\Tlim$ on sustainable capacity (solid, left axis) and cross-node read share (dashed, right axis) on tuning seeds 21--24.}
    \label{fig:tier_limit}
\end{figure}

\paragraph{Why Aggregate Hit Rate Fails to Predict Capacity.}
In Table~\ref{tab:main_results}, every shared-pool policy (\textbf{C}, \textbf{D}, \textbf{D1}, \textbf{E}, \textbf{F}, \textbf{G}, \textbf{V}, \textbf{P}) attains nearly the same aggregate token hit rate ($92.8$--$93.5\%$ on 3P synthetic and $92.6$--$93.2\%$ on 3P AgentX), yet sustainable throughput differs by $58\%$ on 3P synthetic ($4.50$ to $7.12\text{ req/s}$), $37\%$ on 3P AgentX ($4.92$ to $6.77\text{ req/s}$), and $82\%$ on 8P ($11.25$ to $20.51\text{ req/s}$). Figure~\ref{fig:tier_limit}(a) explains this divergence by breaking down served tokens across storage tiers. Under \textbf{C}, $53.1\%$ of prompt tokens come from remote DRAM and $11.0\%$ from remote SSD, creating heavy interconnect queueing. Greedy minimum-TTFT (\textbf{D}) cuts remote DRAM tokens to $26.4\%$ and remote SSD tokens to $1.6\%$, but LRU eviction still leaves $27.9\%$ of tokens on local SSD. Combining reuse-value retention with \textsc{DB-MinWork} (\textbf{F}) raises local DRAM service to $60.9\%$ of tokens on synthetic traffic ($69.5\%$ on AgentX) while reducing remote DRAM tokens to $12.2\%$ and local SSD tokens to $23.1\%$. Tier placement and link contention, rather than aggregate hit rate alone, govern sustainable capacity in tiered KV pools.

\subsection{Ablation and Design-Space Analysis}
\label{sec:ablation}

\paragraph{Isolating Routing and Retention.}
Comparing \textbf{E}, \textbf{V}, \textbf{D1}, \textbf{F}, \textbf{G}, and \textbf{P} against the minimum-TTFT shared-pool baseline (\textbf{D}) separates the role of each component:
\begin{itemize}[leftmargin=1.5em,itemsep=2pt]
    \item \textbf{Routing without value retention (\textbf{E} and \textbf{V} vs.\ \textbf{D}):} Modifying only the routing rule under LRU shifts capacity by $-4.8\%$ (\textbf{E}) and $+0.9\%$ (\textbf{V}) on 3P synthetic, $-1.4\%$ and $-0.6\%$ on 3P AgentX, and $-0.7\%$ (\textbf{E}) on 8P. At the same time, \textbf{E} cuts cross-node KV reads by more than half ($30.2\% \to 13.4\%$ on 3P synthetic, $24.0\% \to 11.6\%$ on AgentX, and $41.9\% \to 19.9\%$ on 8P).
    \item \textbf{Value retention without routing change (\textbf{D1} vs.\ \textbf{D}):} Replacing LRU with reuse-value retention increases sustainable capacity by $+17.2\%$ on 3P synthetic ($5.83 \to 6.83\text{ req/s}$), $+14.2\%$ on 3P AgentX ($5.83 \to 6.66\text{ req/s}$), and $+15.2\%$ on 8P ($16.28 \to 18.76\text{ req/s}$).
    \item \textbf{Coupled routing and retention (\textbf{F} and \textbf{P} vs.\ \textbf{D}):} Pairing value retention with \textsc{DB-MinWork} (\textbf{F}) preserves most of \textbf{D1}'s capacity gain ($+15.9\%$, $+12.2\%$, and $+13.0\%$ over \textbf{D}) while cutting cross-node KV reads by $44$--$60\%$ relative to \textbf{D} ($30.2\% \to 13.4\%$, $24.0\% \to 13.6\%$, and $41.9\% \to 16.9\%$). Pairing value retention with \textsc{CP-Route} (\textbf{P}) produces super-additive gains: although congestion-priced routing alone (\textbf{V}) changes capacity by less than $1\%$ over \textbf{D} and value retention alone (\textbf{D1}) adds $+14$--$17\%$, combining them in \textbf{P} yields $+22.1\%$ on 3P synthetic, $+16.1\%$ on 3P AgentX, and $+26.0\%$ on 8P. Higher DRAM hit density reduces baseline service times, allowing congestion-priced dispatch to offload transient bursts without saturating peer links.
    \item \textbf{Conditional enhancements (\textbf{G} vs.\ \textbf{F}):} Enabling idle-bandwidth prefetching and aging-protected SJF shifts capacity by $+0.7\%$ on 3P synthetic, $+1.6\%$ on 3P AgentX, and $-3.0\%$ on 8P, justifying keeping both mechanisms optional rather than mandatory.
\end{itemize}

\paragraph{Capacity vs.\ Cross-Node Traffic Across $\Tlim$.}
Figure~\ref{fig:tier_limit}(b) sweeps $\Tlim \in [0.3, 3.0]\text{ s}$ on tuning seeds $21$--$24$ for synthetic traffic and AgentX \texttt{split=0}. Tight thresholds ($\Tlim = 0.3\text{ s}$) mimic greedy minimum-TTFT, generating $30.6\%$ and $26.4\%$ remote reads. Widening $\Tlim$ monotonically lowers cross-node transfers to $6.4\%$ and $7.4\%$ at $\Tlim = 3.0\text{ s}$ by letting more turns wait briefly for local DRAM. Capacity remains stable around $\Tlim = 1.5\text{ s}$ ($0.5\,\Tslo$), where cross-node reads already drop to $14.0\%$ and $14.8\%$ before overly permissive thresholds erode tail headroom above $2.5\text{ s}$. Relative to \textbf{P}, \textbf{F} ($\Tlim = 1.5\text{ s}$) trades $3.4$--$10.3\%$ maximum throughput for $41$--$54\%$ fewer cross-node reads and a single interpretable threshold parameter.

\paragraph{Extensions That Did Not Improve Capacity.}
Table~\ref{tab:negative_ablations} reports tuning-seed ablations ($21$--$24$) of eight candidate extensions added to Policy \textbf{P} ($6.96\text{ req/s}$ baseline). Five extensions (max-bottleneck utilization $\max(\rho_{\mathrm{npu}}, \rho_{\mathrm{ssd}}, \rho_{\mathrm{net}})$, hard SLO candidate filtering at $0.8\,\Tslo$, shared-prefix replication after $3$ remote reads, standalone aging SJF, and varying $\pi_{\max} \in \{0.5, 5.0\}$) changed capacity by at most $1.0\%$, within seed variance. Three variants reduced capacity: unconditional prefetching on \textbf{P} ($-2.9\%$, competing with demand SSD reads near saturation), splitting eviction value into per-tier marginal gains with per-resource congestion prices ($-5.1\%$, under-protecting high-recompute prefixes in DRAM), and lengthening the revisit window to $H = 300\text{ s}$ ($-7.0\%$, retaining long-idle sessions at the expense of imminent arrivals). We therefore keep the core loop minimal.

\begin{table}[t]
\centering
\footnotesize
\caption{Ablation of eight candidate extensions on top of Policy \textbf{P} on 3P Synthetic tuning seeds 21--24.}
\label{tab:negative_ablations}
\setlength{\tabcolsep}{5.5pt}
\begin{tabularx}{\linewidth}{@{}lrrX@{}}
\toprule
\textbf{Variant (relative to P)} & \textbf{Cap.\ (req/s)} & \textbf{$\Delta$ vs.\ P} & \textbf{Mechanism / Observed Behavior} \\
\midrule
P (reference, $H=60\text{ s}, \pi_{\max}=2$) & $6.96$ & $0.0\%$ & Congestion-priced routing + unified value eviction \\
+ Max-bottleneck utilization $\rho$          & $6.96$ & $0.0\%$ & Same active bottleneck under balanced link rates \\
+ Hard SLO candidate filter ($0.8\,\Tslo$)   & $6.92$ & $-0.6\%$ & Redundant once congestion pricing is active \\
+ Shared-prefix hotspot replication          & $7.00$ & $+0.5\%$ & Within seed noise; extra copies consume DRAM \\
+ Aging-protected SJF alone                  & $7.00$ & $+0.5\%$ & Small effect when $8\text{K}$ chunking bounds stalls \\
+ Price cap $\pi_{\max} = 0.5$ / $5.0$       & $6.96$ / $7.03$ & $0.0\%$ / $+1.0\%$ & Insensitive across a $10\times$ parameter range \\
+ Unconditional prefetching on P             & $6.76$ & $-2.9\%$ & Contends with critical-path SSD reads at high load \\
+ Tier- \& resource-split value pricing      & $6.61$ & $-5.1\%$ & Weakens DRAM protection of high-recompute entries \\
+ $300\text{ s}$ revisit horizon ($H=300$)   & $6.47$ & $-7.0\%$ & Over-retains slow or terminated sessions in DRAM \\
\bottomrule
\end{tabularx}
\end{table}

\subsection{Hardware Sensitivity Analysis}
\label{sec:sensitivity}

\begin{figure}[t]
    \centering
    \includegraphics[width=\linewidth]{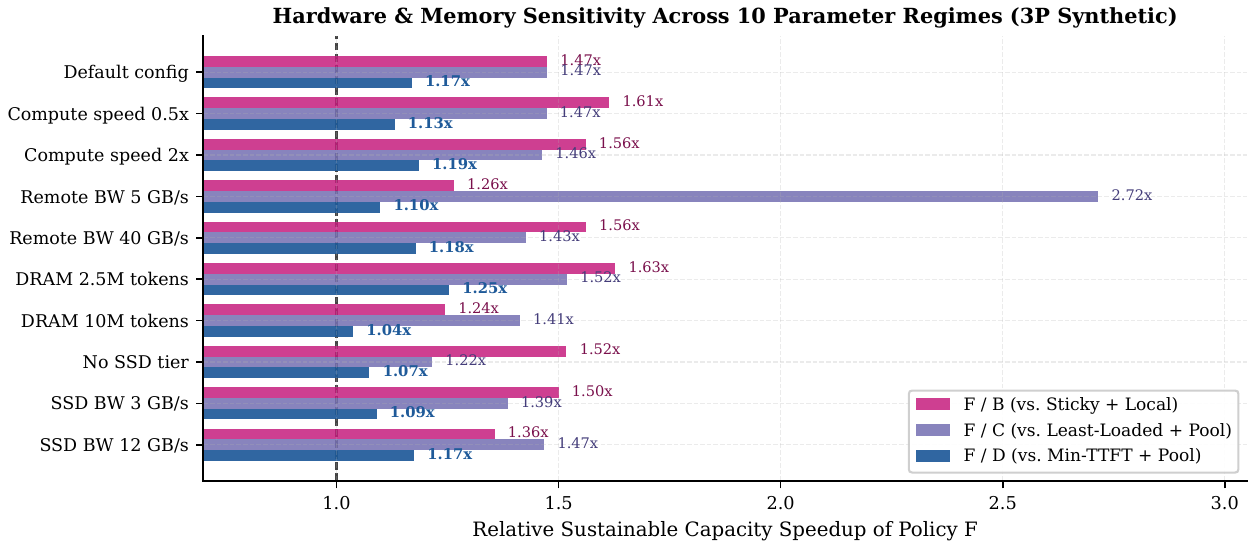}
    \caption{Relative sustainable capacity speedup of Policy \textbf{F} over sticky local (\textbf{B}), least-loaded shared pool (\textbf{C}), and greedy min-TTFT shared pool (\textbf{D}) across $10$ hardware configurations (3P Synthetic, 3-seed means).}
    \label{fig:sensitivity}
\end{figure}

Figure~\ref{fig:sensitivity} tests whether the gains hold across $10$ hardware regimes on 3P synthetic traffic, varying compute speed ($0.5\times$, $2\times$), remote interconnect bandwidth ($5$ and $40\text{ GB/s}$), per-instance DRAM ($2.5\text{M}$ and $10\text{M}$ tokens), SSD availability (no SSD), and SSD bandwidth ($3$ and $12\text{ GB/s}$).

Policy \textbf{F} outperforms all three baselines in every regime: $1.24\times$--$1.63\times$ over \textbf{B}, $1.22\times$--$2.72\times$ over \textbf{C}, and $1.04\times$--$1.25\times$ over \textbf{D}. Three trends stand out:
\begin{enumerate}[leftmargin=1.5em,itemsep=2pt]
    \item \textbf{Tight DRAM budgets amplify value-retention gains:} Halving DRAM to $2.5\text{M}$ tokens increases \textbf{F}/\textbf{D} from $1.17\times$ to $1.25\times$ ($4.80$ vs.\ $3.83\text{ req/s}$), whereas doubling DRAM to $10\text{M}$ tokens narrows \textbf{F}/\textbf{D} to $1.04\times$ ($8.65$ vs.\ $8.34\text{ req/s}$) because most active sessions fit in DRAM even under LRU.
    \item \textbf{DRAM--SSD tiering accounts for most of the retention advantage:} Removing the SSD tier drops \textbf{F}/\textbf{D} from $1.17\times$ to $1.07\times$ ($3.96$ vs.\ $3.69\text{ req/s}$). With both tiers present, value eviction keeps imminent arrivals in DRAM while preserving slower tool sessions on SSD instead of forcing multi-second recomputations.
    \item \textbf{Limited interconnect bandwidth penalizes cache-oblivious pooling:} At $5\text{ GB/s}$ remote bandwidth, \textbf{C} drops from $4.59$ to $2.14\text{ req/s}$ (raising \textbf{F}/\textbf{C} to $2.72\times$), whereas \textbf{F} sustains $5.80\text{ req/s}$ by serving $87\%$ of requests locally.
\end{enumerate}

\subsection{Robustness and TTFT Predictor Calibration}
\label{sec:robust_pred}

\begin{figure}[t]
    \centering
    \includegraphics[width=\linewidth]{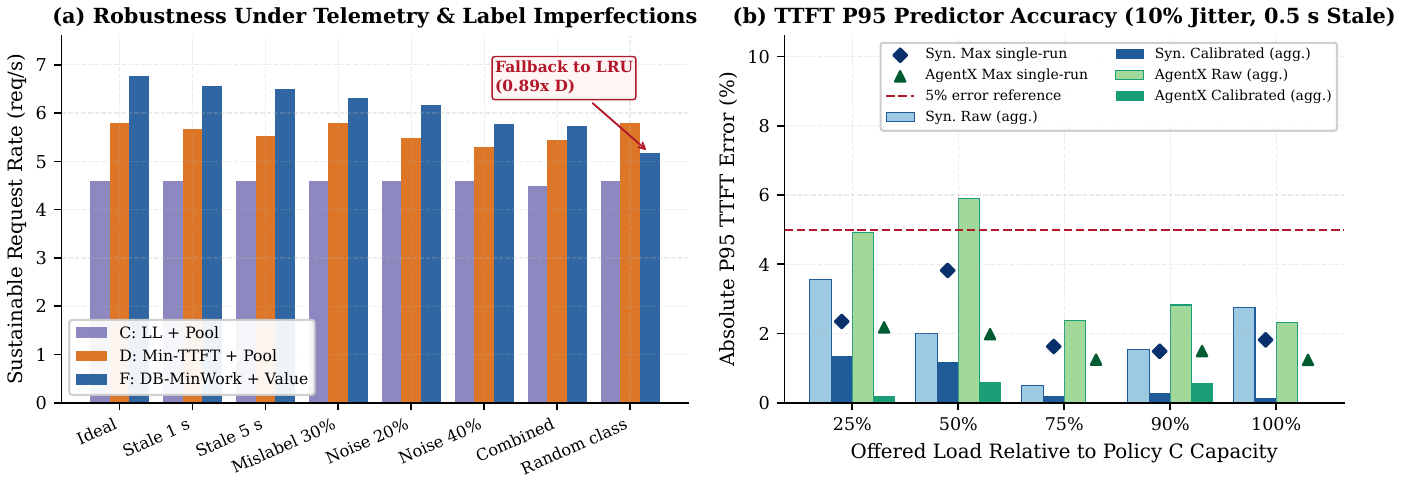}
    \caption{(a)~Sustainable capacity of \textbf{C}, \textbf{D}, and \textbf{F} under prediction noise, state staleness, revisit-class mislabeling, and combined perturbations (3P Synthetic, 3-seed means). (b)~Absolute TTFT P95 prediction error of Policy \textbf{F} across five load levels ($25$--$100\%$ of Policy \textbf{C} capacity) under $10\%$ execution jitter and $0.5\text{ s}$ state staleness.}
    \label{fig:robust_pred}
\end{figure}

\paragraph{Sensitivity to Telemetry Noise, Staleness, and Misclassification.}
Figure~\ref{fig:robust_pred}(a) evaluates \textbf{C}, \textbf{D}, and \textbf{F} under seven perturbation settings on 3P synthetic traffic: per-candidate log-normal TTFT prediction noise ($\sigma = 0.2, 0.4$), periodic queue-state staleness ($1\text{ s}, 5\text{ s}$), revisit-class mislabeling ($30\%$ and $100\%$ uniform random), and a combined four-way perturbation ($20\%$ prediction noise, $1\text{ s}$ staleness, $30\%$ mislabeling, and $10\%$ step execution jitter).

Heartbeat staleness of $1\text{ s}$ and $5\text{ s}$ lowers \textbf{F}'s capacity by only $3.1\%$ and $3.9\%$ ($6.56$ and $6.50\text{ req/s}$, maintaining $1.16\times$ and $1.18\times$ over \textbf{D}) because shadow backlog accounting tracks newly dispatched work between heartbeats. Under $20\%$ prediction noise or $30\%$ class mislabeling, \textbf{F} retains $6.17$ and $6.32\text{ req/s}$ ($1.12\times$ and $1.09\times$ over \textbf{D}); under the combined perturbation, \textbf{F} reaches $5.72\text{ req/s}$ ($1.05\times$ \textbf{D}, $1.27\times$ \textbf{C}). When revisit classes are replaced by $100\%$ random labels, however, \textbf{F} drops by $23.5\%$ to $5.17\text{ req/s}$ ($0.89\times$ \textbf{D}), as random hazard lookups misorder active victims. This failure mode motivates the online utility monitor in Section~\ref{sec:enhancements}, which reverts retention to LRU when revisit labels lose predictive accuracy.

\paragraph{TTFT P95 Calibration Under Jitter and Staleness.}
Table~\ref{tab:pred_accuracy} and Figure~\ref{fig:robust_pred}(b) evaluate P95 TTFT estimation for Policy \textbf{F} across five load levels ($25\%, 50\%, 75\%, 90\%, 100\%$ of Policy \textbf{C}'s capacity) with $10\%$ per-step execution jitter and $0.5\text{ s}$ state staleness, calibrating $q_{\mathrm{cal}}$ on seeds $51$--$56$ and testing on $8$ disjoint seeds ($41$--$48$). Because the predictor shares the simulator's base compute and bandwidth equations, this experiment isolates online quantile calibration against execution jitter and telemetry delay rather than hardware profiling error. Uncalibrated P95 error ranges from $0.5\%$ to $3.6\%$ on synthetic traffic and $2.3\%$ to $5.9\%$ on AgentX. Multiplicative quantile calibration reduces aggregate P95 error to $\le 1.3\%$ on synthetic and $\le 0.6\%$ on AgentX at every load level, with maximum single-run error bounded at $3.8\%$ and $2.2\%$.

The last column of Table~\ref{tab:pred_accuracy} shows that measured P95 TTFT itself exhibits a seed-to-seed coefficient of variation (CV) of $2.3\%$--$18.6\%$ (peaking at $50\%$ synthetic load where the 95th percentile straddles the DRAM-to-SSD latency step). Because single-run tail variance can exceed $5\%$ even under an unbiased predictor, tail-latency model validation should aggregate across multiple steady-state runs.

\begin{table}[t]
\centering
\footnotesize
\caption{TTFT P95 prediction error of Policy \textbf{F} across five load levels ($25$--$100\%$ of Policy \textbf{C} capacity) under $10\%$ execution jitter and $0.5\text{ s}$ state staleness (calibrated on seeds $51$--$56$, evaluated on $8$ held-out seeds $41$--$48$).}
\label{tab:pred_accuracy}
\setlength{\tabcolsep}{4.8pt}
\begin{tabular}{@{}l r r r r r r@{}}
\toprule
\textbf{Workload / Load} & \textbf{Rate (req/s)} & \textbf{Meas.\ P95 (s)} & \textbf{Raw Err.} & \textbf{Cal.\ Err.} & \textbf{Max Single-Run} & \textbf{Empirical CV} \\
\midrule
\multicolumn{7}{@{}l}{\textit{3P Synthetic ($100\% = 4.50\text{ req/s}$)}} \\
\quad $25\%$  & 1.12 & 0.70 & $+3.6\%$ & $-1.3\%$ & $2.3\%$ & $3.0\%$ \\
\quad $50\%$  & 2.25 & 0.99 & $+2.0\%$ & $-1.2\%$ & $3.8\%$ & $18.6\%$ \\
\quad $75\%$  & 3.37 & 1.30 & $-0.5\%$ & $-0.2\%$ & $1.6\%$ & $9.0\%$ \\
\quad $90\%$  & 4.05 & 1.43 & $-1.5\%$ & $-0.3\%$ & $1.5\%$ & $4.8\%$ \\
\quad $100\%$ & 4.50 & 1.50 & $-2.8\%$ & $-0.1\%$ & $1.8\%$ & $4.3\%$ \\
\midrule
\multicolumn{7}{@{}l}{\textit{3P AgentX Held-Out ($100\% = 4.92\text{ req/s}$)}} \\
\quad $25\%$  & 1.23 & 0.89 & $+4.9\%$ & $+0.2\%$ & $2.2\%$ & $2.3\%$ \\
\quad $50\%$  & 2.46 & 1.05 & $+5.9\%$ & $-0.6\%$ & $2.0\%$ & $3.0\%$ \\
\quad $75\%$  & 3.69 & 1.32 & $+2.4\%$ & $+0.0\%$ & $1.2\%$ & $2.8\%$ \\
\quad $90\%$  & 4.43 & 1.54 & $-2.8\%$ & $-0.6\%$ & $1.5\%$ & $2.5\%$ \\
\quad $100\%$ & 4.92 & 1.76 & $-2.3\%$ & $+0.0\%$ & $1.2\%$ & $5.0\%$ \\
\bottomrule
\end{tabular}
\end{table}

\section{Discussion}
\label{sec:discussion}

\paragraph{Integration into Disaggregated Serving Stacks.}
Our control loop maps directly onto production PD-disaggregated stacks such as vLLM paired with Mooncake or similar distributed KV stores~\cite{kwon2023pagedattention,qin2025mooncake,ling2026core}. The structural TTFT estimator and router run in the PD proxy's prefill dispatch hook, consuming periodic queue-backlog and channel-occupancy counters from prefill workers. Reuse-value retention replaces the victim comparator inside the host DRAM/SSD KV backend, using session identifiers and optional tool-category headers forwarded by the proxy. On physical clusters, offline microbenchmarks over prompt lengths and chunk sizes initialize $(v, \alpha, c_0, \mathrm{BW})$, while per-path residual tracking and quantile calibration adapt to runtime drift.

\paragraph{Composing Prefill Scheduling with Full-Stack Optimizations.}
Our experiments also quantify the throughput envelope of prefill-pool scheduling and retention alone. Once a shared KV pool already delivers $> 90\%$ token hit rate, coupling cache-aware routing with reuse-value DRAM/SSD retention raises sustainable prefill capacity by $1.12\times$--$1.82\times$ over shared-pool baselines (and up to $2.50\times$ over sticky local caching) by shifting hits from SSD and remote links into local DRAM. Larger end-to-end cluster gains require combining this prefill control plane with cross-tier HBM-to-host exclusive caching and rewrite-aware block reclamation~\cite{ling2026core}, decode-pool load balancing~\cite{bu2026balanceroute}, and kernel-level execution optimizations.

\paragraph{Limitations and Future Work.}
Our simulator models prefill-pool queueing, serialized multi-channel KV transfers, and session-granularity DRAM/SSD retention under Poisson session arrivals, abstracting away decode-pool execution, P-to-D KV transfer contention, distinct HBM residency above host DRAM, block-level intra-session tail eviction, and bursty non-stationary arrival processes. Deploying the controller on a physical multi-node PD-disaggregated cluster to measure hardware calibration residuals, block-level eviction overhead, and end-to-end TTFT/TPOT interactions is the primary direction for future work.

\section{Related Work}
\label{sec:related}

\paragraph{Disaggregated Serving and Hierarchical KV Pools.}
DistServe~\cite{zhong2024distserve} and Splitwise~\cite{patel2024splitwise} separate prefill and decode instances to eliminate phase interference, and CloudMatrix384~\cite{zuo2025cloudmatrix384} scales disaggregated serving across high-bandwidth peer-to-peer fabrics. CachedAttention~\cite{gao2024cachedattention}, Mooncake~\cite{qin2025mooncake}, LMCache~\cite{liu2025lmcache}, and Strata~\cite{xie2026strata} extend KV storage across host DRAM and SSDs. CoRE~\cite{ling2026core} eliminates HBM--host mirroring and cross-instance isolation by managing each KV block as a single globally reachable logical object. Our soft-holder residency complements these storage engines by coupling single-copy placement with cost-driven routing and tiered value eviction.

\paragraph{Cache-Aware Request Routing.}
Preble~\cite{srivatsa2025preble} co-optimizes prefix locality and load balance across serving instances. DualMap~\cite{yuan2026dualmap} hashes each prefix to two candidate nodes, preferring affinity below an SLO threshold and rebalancing hotspots via prefix splitting. LMetric~\cite{zhang2026lmetric} scores colocated instances by multiplying uncached tokens and active batch size without tuning weights. Vesta~\cite{zou2026vesta} separates session holding from execution and prices queueing externalities via an Erlang-C factor, while BalanceRoute~\cite{bu2026balanceroute} balances data-parallel decode workers. Unlike prior routers, we couple routing with reuse-value DRAM/SSD retention through a shared cost model and compare single-parameter deadline-bounded routing against congestion-priced routing.

\paragraph{Reuse-Aware KV Eviction and Prefetching.}
Production engines such as vLLM~\cite{kwon2023pagedattention} and SGLang~\cite{zheng2024sglang} evict cached prefixes in block or radix-tree LRU order, even though production traces exhibit category-dependent reuse lifetimes~\cite{wang2025kvcachewild,nixon2026yearserving}. Continuum~\cite{li2025continuum} assigns tool-aware KV time-to-live windows; CacheWise~\cite{tiwari2026cachewise} clusters tool metadata to estimate remaining return time for single-node eviction; TripleKV~\cite{jaiswal2026triplekv} predicts tool completion to prefetch KV from SSD to DRAM; KVFlow~\cite{pan2025kvflow} uses multi-agent workflow graphs; and UniCache~\cite{ouyang2026unicache}, RR-Evict~\cite{pan2026rrevict}, and APP~\cite{ling2026core} refine multi-session prefix eviction via category queues, round-robin tail reclamation, and rewrite-aware return-time portfolios. We extend hazard-conditioned expected-savings-per-token retention to multi-instance DRAM/SSD pools coupled with online routing.

\paragraph{Execution-Time Modeling and Intra-Instance Scheduling.}
Sarathi-Serve~\cite{agrawal2024sarathi} bounds prefill stalls via chunked continuous batching. SLO-Aware Scheduling~\cite{huang2025sloaware} fits analytical latency models to prioritize multi-SLO batches, and ASP~\cite{chikhi2026asp} uses predicted sequence lengths to balance multi-instance rollout batches. We incorporate wait--load overlap, multi-channel transfer contention, and online quantile calibration into analytical TTFT modeling for disaggregated prefill pools.

\section{Conclusion}
\label{sec:conclusion}

In disaggregated prefill clusters with tiered DRAM and SSD KV pools, multi-turn agentic workloads couple request routing with cache retention. We presented a closed-loop scheduling framework built on a shared structural TTFT cost model that captures overlapped queueing and multi-channel KV transfers, dynamic recomputation fallback, and online quantile calibration. Combining single-authority soft-holder residency and hazard-conditioned expected-savings-per-token retention with deadline-bounded minimum-work routing (\textsc{DB-MinWork}) or congestion-priced routing (\textsc{CP-Route}) improves sustainable SLO-compliant capacity by $1.33\times$--$1.82\times$ over least-loaded shared-pool dispatch, $1.49\times$--$2.50\times$ over sticky local caching, and $1.12\times$--$1.26\times$ over greedy minimum-TTFT routing across synthetic and real Claude Code workloads. Our ablations show that tier residency rather than aggregate hit rate governs capacity in shared pools, that DRAM/SSD reuse-value retention provides the primary capacity gain while \textsc{DB-MinWork} halves cross-node KV transfers, and that online utility monitoring with LRU fallback protects throughput when revisit signals degrade.

\bibliographystyle{plain}
\bibliography{references}

\end{document}